\documentclass[twocolumn,trackchanges]{aastex701}

\begin{document}

\title{Galactic Outflows Regulate r-Process Enrichment from Neutron Star Mergers}

\author[0000-0002-9397-3658, sname=Tsujimoto]{Takuji Tsujimoto}
\affiliation{National Astronomical Observatory of Japan, Mitaka, Tokyo 181-8588, Japan}
\email[show]{taku.tsujimoto@nao.ac.jp}  

\author[0000-0002-2154-8740, sname=Baba]{Junichi Baba}
\affiliation{Amanogawa Galaxy Astronomy Research Center, Kagoshima University, 1-21-35 Korimoto, Kagoshima 890-0065, Japan}
\affiliation{National Astronomical Observatory of Japan, Mitaka, Tokyo 181-8588, Japan}
\email{junichi.baba@sci.kagoshimau.ac.jp}


\begin{abstract}
The origin of r-process elements remains a longstanding problem in astrophysics. Although neutron star mergers (NSMs) are now widely recognized as a verified production site, it has been argued that they alone cannot reproduce the observed abundance patterns of Galactic disk stars. Here we show that supernova (SN)-driven outflows into the halo, which preferentially remove Fe and $\alpha$ elements, fundamentally alter how r-process enrichment from NSMs is recorded in stellar abundances. Because these outflows temporarily remove a fraction of SN products from the star-forming gas for periods of order 100 Myr before they are re-accreted, whereas NSM ejecta remain in the 
disk, a substantial fraction of SN enrichment is delayed relative to r-process enrichment from NSMs, despite the intrinsic delay times of NSMs. Our results reproduce the observed r-process-to-Fe evolution without invoking r-process production in specific types of SNe, such as magneto-rotational SNe or collapsars, instead identifying Galactic recycling as the key regulator of r-process enrichment. Extending this framework to the outflow-dominated Galactic bulge, we show that the [r-process/Fe] ratio exhibits no plateau and instead peaks at [Fe/H] $\sim $ -1.5, giving rise to r-II stars, consistent with current, albeit limited, observations. This provides a testable prediction through Eu measurements of metal-poor bulge stars. Moreover, r-II stars can also emerge in the thin disk under sufficiently strong Galactic recycling, consistent with their recent discovery. Accordingly, our study offers a new perspective on the origin and evolution of r-process elements in the era following the detection of GW170817.
\end{abstract}



\section{Introduction} 

The origin of r-process elements remains unresolved despite the detection of gravitational waves from the neutron star merger (NSM) GW170817. 
This event provided compelling evidence that NSMs are a major site of r-process nucleosynthesis. Nevertheless, whether NSMs alone can account for the observed Galactic chemical evolution is still under debate. Various studies have explored this issue from different perspectives, including the role of short merger timescales, metallicity-dependent merger probabilities, additional Eu sources, and stochastic enrichment \citep[e.g.,][]{Matteucci_2014, Simonetti_2019, Cavallo_2021}. The difficulty stems from the relatively long delay times of NSMs, which cannot readily account for the observed r-process abundances in Galactic stars \citep[e.g.,][]{Cote_2019, Siegel_2019, Tsujimoto_2021}. Figure 1 illustrates this discrepancy, showing that the observed [Eu/Fe] values of low-metallicity stars are substantially higher than those predicted from NSMs alone; throughout this paper, we use Eu as a tracer of r-process enrichment. In this context, an additional r-process source with a much shorter delay time than that of NSMs may be required. A natural possibility is the existence of r-process production associated with the collapse of massive stars. Indeed, two promising r-process sites of this kind have been proposed theoretically:~magneto-rotational supernovae \citep[MR-SNe, e.g.,][]{Winteler_2012, Nishimura_2015} and collapsars \citep[e.g.,][]{Siegel_2019, Li_2023}.

However, recent two- and three-dimensional simulations of MR-SNe suggest that the production of substantial amounts of heavy r-process elements is highly sensitive to the magnetic field configuration and neutrino irradiation and remains difficult under realistic physical conditions \citep{Mosta_2018, Halevi_2018}\footnote{\citet{Reichert_2023} identified several mechanisms for heavy r-process production in MR-SNe, including prompt ejection of neutron-rich matter and late-time ejection associated with changes in the proto-neutron star structure. However, the resulting yields depend strongly on the physical conditions and dimensionality of the simulations.}. Likewise, a recent collapsar study suggests that neutron-rich outflows capable of producing heavy r-process nuclei may be difficult to achieve \citep{Dean_2024}, though this study does not include the effects of large-scale magnetic fields, which could facilitate the production of such outflows. In addition, recent JWST observations of a long GRB, which is thought to be associated with a collapsar, revealed no clear signature of r-process nucleosynthesis \citep{Blanchard_2024}, providing a rare observational test of heavy r-process production in collapsars. These findings motivate us to investigate whether the discrepancy shown in Fig.~1 can be resolved by revisiting the role of NSMs in enriching the Galactic interstellar medium, without requiring additional r-process sources.

\begin{figure}[t!]
\includegraphics[width=\columnwidth]{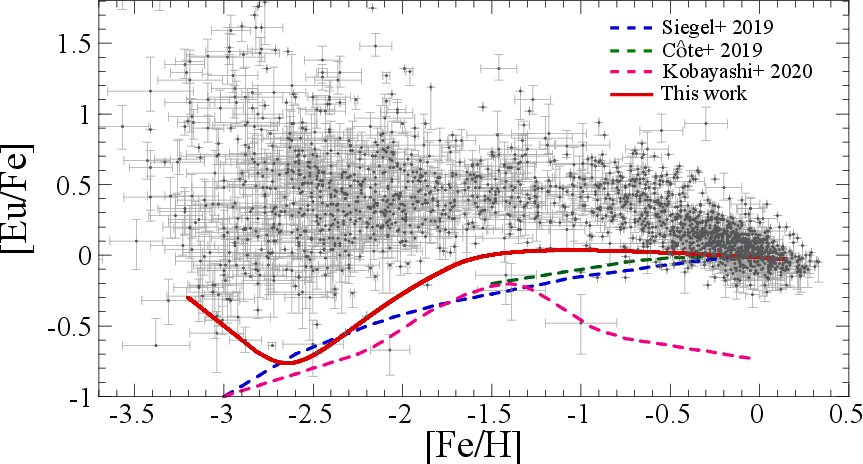}
\caption{Evolutionary tracks of [Eu/Fe] predicted by models assuming NSMs as the sole source of Eu, compared with observational data for Galactic stars from the SAGA database \citep{Suda_2008}. The SAGA abundances are adopted as compiled, excluding Eu upper limits, without further homogenization of measurements from the original references. We do not distinguish between thick- and thin-disk stars in the observational sample, since their [Eu/Fe] distributions show no clear systematic difference, unlike their [Mg/Fe] distributions \citep{Tsujimoto_2019}. The curves show the results of \citet{Siegel_2019}, \citet{Cote_2019}, \citet{Kobayashi_2020}, and this study by the model without Galactic recycling (see \S 3). The theoretical curves from previous studies are shown with their original normalizations, without any rescaling or vertical shifts.}
\label{}
\end{figure}

In conventional Galactic chemical evolution models, the evolution of abundance ratios ([X/Fe]) is primarily governed by the delay time between star formation and the release of elements into the interstellar medium by different nucleosynthetic sources, as exemplified by the characteristic knee in the [$\alpha$/Fe] trend. These enrichment timescales are generally assumed to be set primarily by the evolutionary timescales of the progenitor systems, such as stellar lifetimes and binary evolution. Consequently, the timing of chemical enrichment has traditionally been viewed as being governed largely by stellar evolution, with the dynamical evolution of galaxies playing a comparatively minor role.

However, this picture overlooks the fact that enrichment events themselves can perturb the interstellar medium. The resulting recycling of enriched gas introduces an additional timescale that depends on how efficiently the ejecta couple to the surrounding interstellar medium. This effect is expected to be particularly important for SNe, which inject sufficient momentum and energy to drive large-scale Galactic outflows \citep[e.g.,][]{MacLow_1999}. When they occur in the Galactic disk, a substantial fraction of their ejecta is transported into the halo and later re-accreted onto the disk, delaying the incorporation of newly synthesized elements into subsequent generations of stars and thereby extending the effective enrichment timescale \citep{Spitoni_2009}. Numerical simulations suggest that the associated gas recycling timescale is typically of order 100 Myr, although it spans a wide range from 50 Myr to 1 Gyr \citep[e.g.,][]{Spitoni_2009, Angles_2017, Christensen_2018, Grand_2019}.

In contrast, NSMs are expected to have a much smaller impact on Galactic gas circulation because they occur as isolated events, unlike the successive supernova explosions that collectively drive Galactic outflows \citep{Muratov_2015}. Their low event rate also makes their contribution to the collective energy and momentum driving Galactic-scale outflows relatively minor. Consequently, NSM ejecta are expected to experience a much shorter recycling delay than SN ejecta.

These considerations suggest a new framework in which Galactic recycling regulates the timing of enrichment. Enrichment events capable of driving large-scale Galactic outflows undergo delayed recycling before their products are reincorporated into the star-forming interstellar medium, whereas those incapable of driving outflows enrich the interstellar medium more directly after the ejecta are released. Consequently, the effective enrichment timescale of NSMs can be substantially shorter than that of SNe despite the long coalescence times of NS binaries. This framework has the potential to alleviate the discrepancy highlighted in Fig.~1 without invoking additional r-process production sites. 

A closely related solution was proposed by \citet{Schonrich_2019} based on differential deposition of NSM and SN ejecta into the multiphase interstellar medium. In their model, NSM ejecta are preferentially incorporated into the cold star-forming gas, whereas a larger fraction of SN ejecta enters the hot phase and is incorporated into the cold phase after a cooling delay. However, the models presented by \citet{Schonrich_2019} do not reproduce the observed [Eu/Fe] plateau over -2$<$[Fe/H]$<$-1 (see Fig.1), a well-established feature also seen in the [$\alpha$/Fe] trend, instead predicting a continuous increase in [Eu/Fe] over this metallicity range. In contrast, our model captures this source dependence through Galactic-scale outflows and subsequent re-accretion, while reproducing the observed plateau (see Section 3). 
Moreover, recent high-resolution simulations provide numerical support for the removal of a substantial fraction of SN ejecta by Galactic outflows \citep{Vijayan_2026}. We note, however, that these simulations neither include NSMs nor consider the subsequent fate of SN ejecta that leave the simulation domain.

In this paper, we introduce the concept that Galactic recycling regulates the effective enrichment timescales of different nucleosynthetic sources, and show that this picture offers a natural solution to the long-standing r-process enrichment problem in the Galactic disk. We then extend this picture to the Galactic bulge, where intense early star formation is expected to have driven stronger Galactic outflows \citep[e.g.,][]{Hopkins_2012}. Our model predicts that bulge stars should exhibit a distinct [Eu/Fe] trend from that of disk stars owing to stronger Galactic recycling. This prediction can be assessed against current observations \citep[e.g.,][]{Howes_2016}, while further measurements of Eu abundances in metal-poor bulge stars will provide a more definitive test of our proposed scenario. Further implications of Galactic recycling are discussed in the concluding section.

\section{ Galactic Chemical Evolution Model} \label{sec:model}

In this section, we describe our Galactic chemical evolution model, focusing on the prescription adopted to incorporate Galactic recycling
into chemical enrichment, guided by current theoretical and numerical studies. We follow the evolution of three elements, Mg, Fe, and Eu,
whose production is attributed to three enrichment sources: core-collapse SNe (CCSNe), Type Ia SNe (SNe Ia), and neutron star mergers (NSMs). 
Our model is based on the standard one-zone chemical evolution framework, modified to include the delayed recycling of newly synthesized elements from SNe. Galactic recycling introduces an additional enrichment delay for the fraction of SN ejecta transported outside the star-forming gas, whereas NSM ejecta are assumed to enrich the star-forming gas without this additional delay.

\subsection{Governing Equations}

We calculate the gas fraction and the abundance of heavy elements in the gas, which is supplied by low-metallicity infall from outside (i.e., the circumgalactic medium). Let $\psi(t)$ be the star formation rate and $A(t)$ be the gas infall rate. The gas fraction $f_g(t)$ evolves according to

\begin{equation}
\frac{df_g}{dt}
=-\psi(t)
+\int_{\max(m_l,m_t)}^{m_u}dm\,
\phi(m)r(m)\psi(t-t_m)
+A(t),
\end{equation}

\noindent where $\phi(m)$ is the initial mass function (IMF), defined as a mass distribution and normalized such that $\int_{m_l}^{m_u}\phi(m) dm=1$, $m_t$ is the turnoff mass corresponding to the stellar lifetime $t_m=t$, and $r(m)$ is the fraction of stellar mass returned to the gas. We assume a Salpeter IMF, $\phi(m)\propto m^{-1.35}$, over the mass range $m_l$=0.05 $M_\odot$ to $m_u$=50 $M_\odot$. The star formation rate is assumed to be proportional to the gas fraction, expressed as $\psi(t)=\nu f_g(t)$, where $\nu=1/\tau_{\rm SF}$ is the star formation efficiency coefficient and $\tau_{\rm SF}$ is the star formation timescale. The gas infall rate is assumed to decline exponentially with time, following $A(t)\propto\exp(-t/\tau_{\rm in})$, where $\tau_{\rm in}$ is the infall timescale.

The evolution of the abundance $Z_i(t)$ of element $i$ (Fe or Mg) in the star-forming gas is described by

\begin{eqnarray}
\frac{d[Z_i(t)f_g(t)]}{dt}
&=&-Z_i(t)\psi(t)
+E_{{\rm cc},i}(t)
+E_{{\rm Ia},i}(t) \nonumber\\
&&+E_{{\rm w},i}(t)
+Z_{A,i}A(t),
\end{eqnarray}

\noindent where $Z_{A,i}$ is the abundance of element $i$ in the infalling gas, assumed to be constant and equal to the initial abundance in the star-forming gas. The contribution from previously existing elements returned by stars is

\begin{equation}
E_{{\rm w},i}(t)
=\int_{\max(m_l,m_t)}^{m_u}dm\,
\phi(m)Z_i(t-t_m)r_w(m)\psi(t-t_m),
\end{equation}

\noindent where $r_w(m)$ is the fraction of stellar mass returned without newly synthesized elements. 

In our model, Galactic recycling is characterized by two source-dependent parameters, \(t_{\rm rec}\) and \(f_{\rm out}\). The effective enrichment rates from CCSNe and SNe Ia, including Galactic recycling, are expressed as

\begin{equation}
E_{s,i}(t)
=(1-f_{{\rm out},s})Q_{s,i}(t)
+f_{{\rm out},s}Q_{s,i}(t-t_{{\rm rec},s}),
\end{equation}

\noindent where $s={\rm cc}$ or ${\rm Ia}$. Here, $Q_{s,i}(t)$ is the production rate of newly synthesized element $i$ before
recycling, $f_{{\rm out},s}$ is the fraction temporarily removed from the star-forming gas, and $t_{{\rm rec},s}$ is the fixed recycling delay. Although recycled ejecta are expected to return over a range of timescales, we approximate this distribution by a single representative recycling time, $t_{\rm rec,s}$, to capture the principal effects of delayed recycling on chemical evolution. The outflow fraction accounts for the fact that Galactic outflows do not remove all newly synthesized material, allowing the remaining ejecta to enrich the local interstellar medium directly. Thus, the direct and recycled contributions are weighted by $1-f_{{\rm out},s}$ and $f_{{\rm out},s}$, respectively.

The production rate from CCSNe, $Q_{{\rm cc},i}(t)$, is given by

\begin{equation}
Q_{{\rm cc},i}(t)
=\int_{\max(m_{l,cc},m_t)}^{m_{u,cc}}dm\,
\frac{\phi(m)}{m}y_{{\rm cc},i}(m)\psi(t-t_m),
\end{equation}

\noindent where $y_{{\rm cc},i}(m)$ is the yield of newly synthesized element $i$ from a CCSN progenitor of mass $m$. We assume that CCSNe originate from stars with initial masses between $m_{l,cc}$=10$M_\odot$ and $m_{u,cc}$=$m_u$. The production rate from SNe Ia, $ Q_{{\rm Ia},i}(t)$, is given by

\begin{eqnarray}
Q_{{\rm Ia},i}(t)
&=&A_{\rm Ia}y_{{\rm Ia},i}
\int_{m_{\rm min,Ia}}^{m_{\rm max,Ia}}dm\,\frac{\phi(m)}{m} \nonumber\\
&&\times
\int_{\tau_{\rm min,Ia}}^{\tau_{\rm max,Ia}}d\tau\,
g_{\rm Ia}(\tau)\psi(t-\tau),
\end{eqnarray}

\noindent where $y_{{\rm Ia},i}$ is the yield of newly synthesized element $i$ per SN Ia event, and $g_{\rm Ia}(\tau)$ is the delay-time distribution (DTD) of SNe Ia, assumed to be proportional to $\tau^{-1}$ over the interval ($\tau_{\rm min, Ia}$, $\tau_{\rm max, Ia}$)=(0.1, 10) Gyr \citep{Maoz_2014}. This DTD describes the total time from star formation to the SN Ia event, including the lifetime of the progenitor star, as is also assumed for the NSM DTD introduced below. Both DTDs are normalized to unity over their respective delay-time intervals. We adopt $A_{\rm Ia}$=0.08, corresponding to the fraction of stars in the mass range ($m_{\rm min,Ia}$, $m_{\rm max,Ia}$)=(3, 8)$ M_\odot$ that produce SNe Ia. 

The nucleosynthesis yields for CCSNe and SNe Ia are taken from \citet{Tsujimoto_1995} and \citet{Iwamoto_1999}, respectively. For CCSNe, we adopt the yields calibrated by \citet{Shigeyama_1998} to reproduce the observed [Mg/Fe] plateau of Galactic halo stars. These yields have also been used in our previous chemical evolution studies, and no further modifications are made in the present work. 

Eu enrichment is assumed to originate from NSMs, whose ejecta are retained in the star-forming gas without recycling. Its evolution is described by

\begin{eqnarray}
\frac{d[Z_{\rm Eu}(t)f_g(t)]}{dt}
&=&-Z_{\rm Eu}(t)\psi(t)
+Q_{{\rm NSM},{\rm Eu}}(t) \nonumber\\
&&+E_{{\rm w},{\rm Eu}}(t)
+Z_{A,{\rm Eu}}A(t).
\end{eqnarray}

\noindent The Eu enrichment rate from NSMs, $Q_{{\rm NSM},{\rm Eu}}(t)$, is given by

\begin{eqnarray}
Q_{{\rm NSM},{\rm Eu}}(t)
&=&A_{\rm NSM}y_{\rm \scriptscriptstyle\mathrm{NSM},Eu}
\int_{m_{l,cc}}^{m_{u,cc}}dm\,\frac{\phi(m)}{m} \nonumber\\
&&\times
\int_{\tau_{\rm min,NSM}}^{\tau_{\rm max,NSM}}d\tau\,
g_{\rm \scriptscriptstyle\mathrm{NSM}}(\tau)\psi(t-\tau),
\end{eqnarray}

\noindent where $y_{{\rm \scriptscriptstyle\mathrm{NSM}, Eu}}$ is the Eu yield per NSM event, and $g_{\rm \scriptscriptstyle\mathrm{NSM}}(\tau)$ is the DTD of NSMs, assumed to be proportional to $\tau^{-1}$ over the interval ($\tau_{\rm min,NSM}$, $\tau_{\rm max,NSM}$)=(0.01, 10) Gyr \citep[e.g.,][]{Paterson_2020}. We assume that the total number of NSMs is one per 300 CCSNe (i.e., $A_{\rm NSM}=1/300$) and that each event ejects $2\times10^{-5}M_\odot$ of Eu \citep{Tsujimoto_2020, Tsujimoto_2021}. The adopted NSM rate relative to that of CCSNe is also supported by our estimate based on the GW170817 observations. A change in the combined normalization of the NSM rate and Eu yield would primarily shift the [Eu/Fe] evolution vertically, without significantly affecting the characteristic features produced by Galactic recycling. The return of previously existing Eu from stars, $E_{{\rm w},{\rm Eu}}$, is defined analogously to $E_{{\rm w},i}$ above. Unlike the SN enrichment terms, the NSM contribution has no additional recycling delay. Throughout this study, we adopt the solar abundances of \citet{Asplund_2009} as the reference for the bracket notation.

In this prescription, the fraction $f_{{\rm out},s}$ of newly synthesized SN elements is temporarily removed from the star-forming gas and returned in full after a fixed delay $t_{{\rm rec},s}$. Thus, Galactic recycling redistributes the enrichment in time without causing a
net loss of newly synthesized metals. The mean enrichment delay for each SN source is therefore increased by $f_{\rm out,s}t_{\rm rec,s}$ relative to its mean intrinsic delay. Since Galactic recycling is applied only to newly synthesized SN elements, its effect on the total gas mass is assumed to be negligible. We neglect the entrainment of ambient interstellar gas by Galactic outflows, including the possible removal of Eu previously deposited in the star-forming gas.

\subsection{Galactic recycling}

We next discuss the physical motivation for the source-dependent recycling parameters adopted in our model. As described in Section 2.1, SNe are assumed to experience delayed recycling through Galactic outflows, whereas NSM ejecta enrich the star-forming gas without Galactic recycling. The specific values of these parameters are discussed below in the context of observational constraints and numerical simulations. In particular, we adopt different values of $t_{\rm rec}$ for CCSNe and SNe Ia, motivated by the different gas environments in which they explode, as discussed below.

For CCSNe, we adopt $t_{\rm rec}$ = 0.2 Gyr for the disk and 0.7 Gyr for the bulge, chosen to reproduce the observed abundance trends while remaining consistent with the range predicted by numerical simulations. The adopted disk value is also consistent with the recycling timescales inferred by \citet{Angles_2017} and \citet{Spitoni_2009}. The dependence of model results on $t_{\rm rec}$ is discussed in  Appendix A. The longer recycling timescale adopted for the bulge is motivated by its more vigorous star-forming environment, where stronger feedback-driven outflows are expected to transport SN ejecta farther from the star-forming region, thereby delaying their 
re-accretion. We note, however, that the actual recycling time also depends on the gravitational potential, gas trajectories, and cooling processes, and is therefore not determined by the strength of feedback alone. For the outflow fraction, $f_{\rm out}$, we explore two values, 0.8 and 0.5, for the disk. The former is motivated by the recent numerical result of \citet{Vijayan_2026}, who found $f_{\rm out}\approx 0.8$ for the solar neighborhood. For the bulge, we adopt a larger value of 0.9, assuming that stronger SN feedback in its intense star-forming environment allows a larger fraction of ejecta to be carried into Galactic outflows.

For SNe Ia, we adopt $t_{\rm rec}$ =0.7 Gyr and $f_{\rm out}$ =1. A longer recycling timescale is motivated by the sustained SNe Ia-driven winds expected after CCSN feedback has established a hot, low-density circumgalactic medium, which should delay the re-accretion of metal-rich gas \citep{Tang_2009}\footnote{Although \citet{Tang_2009} considered the Galactic bulge, the underlying mechanism is not specific to the bulge but should generally apply to SNe Ia occurring in a hot, diffuse medium created by preceding CCSNe.}. The adopted value of $f_{\rm out}$ is supported by the recent numerical study of \citet{Vijayan_2026}, who found that $\sim$90\% of SNe Ia ejecta escape into the halo, compared to $\sim$80\% for CCSNe. We therefore adopt $f_{\rm out}=1$ as a simplified approximation, since $f_{\rm out}=0.9$ and 1.0 yield nearly indistinguishable results, with their difference having only a minor impact on the late time evolution. 

For NSMs, as described in Section 2.1, we assume $t_{\rm rec}$=0 and $f_{\rm out}$=0. Unlike SNe, NSMs are rare, isolated events occurring at a much lower rate and are therefore unlikely to generate or sustain large-scale Galactic outflows. We note, however, that a fraction of the NSM ejecta may be entrained in SN-driven outflows and thus undergo delayed enrichment, as in the case of SN ejecta. Nevertheless, the abrupt and substantial r-process enrichment observed in the ultra-faint dwarf galaxy (UFD) Reticulum II at [Fe/H] $\approx$-3 \citep{Ji_2016} suggests that efficient enrichment of star-forming gas by NSM ejecta can occur at a very early stage of chemical evolution, even in a galaxy with a shallow gravitational potential. Motivated by this observational finding, and given the difficulty in quantifying the efficiency of such entrainment, we assume as a zeroth-order approximation that NSM ejecta are incorporated directly into the local interstellar medium without Galactic recycling. We also note that, as in conventional one-zone chemical evolution models, we adopt the instantaneous mixing approximation for both SN and NSM ejecta once they enter or return to the local ISM. Thus, cooling and mixing timescales within the ISM are not explicitly taken into account in the present model.

Another relevant issue is the effect of natal kicks on the spatial distribution of NSMs. Although natal kicks can alter this distribution, their inclusion in simulations has been shown to increase the scatter in r-process abundances, particularly at low metallicities, while having a relatively modest impact on the median abundance evolution \citep{Voort_2022}. These results suggest that natal kicks would not substantially alter the overall trend of [Eu/Fe] evolution predicted by our model but may account for part of the observed scatter around this trend.

Turning to the re-accretion of recycled SN ejecta, we assume that they return to the same Galactocentric radius from which they were ejected.  This simplification allows us to isolate the effects of delayed recycling on chemical enrichment without introducing additional radial transport. We note, however, that numerical simulations predict some degree of radial displacement of recycled gas;~\citet{Melioli_2008,Melioli_2009} found that fountain gas may fall back at slightly smaller Galactocentric radii, whereas \citet{Grand_2019} reported that recycled gas may be re-accreted at larger Galactocentric radii owing to its interaction with the hot halo gas.

\begin{deluxetable*}{lccccccc}
\tablecaption{Model Parameters for Galactic Chemical Evolution
\label{tab:parameters}}
\tablehead{
\colhead{Model} &
\colhead{$t_{\rm rec,cc}$} &
\colhead{$f_{\rm out,cc}$} &
\colhead{$t_{\rm rec,Ia}$} &
\colhead{$f_{\rm out,Ia}$} &
\colhead{$\tau_{\rm SF}$} &
\colhead{$\tau_{\rm in}$} &
\colhead{SF duration}
}
\startdata
Thick disk                  & 0.2 & 0.8, 0.5 & 0.7 & 1.0 & 1.0  & 0.5 & 2.5 \\
Thin disk                   & 0.2 & 0.8      & 0.7 & 1.0 & 2.5  & 5.0 & 8.0 \\
Bulge                       & 0.7 & 0.9      & 0.7 & 1.0 & 0.25 & 0.3 & 1.5 \\
Very strong recycling       & 1.3 & 0.9      & 1.5 & 1.0 & 0.25 & 0.3 & 1.5 \\
Extremely strong recycling  & 1.9 & 1.0      & 1.9 & 1.0 & 0.25 & 0.3 & 2.0
\enddata
\tablecomments{All timescales and the star formation
duration are given in Gyr. For the thick disk, two values
of $f_{\rm out,cc}$, 0.8 and 0.5, are explored to
examine the dependence of the results on the
outflow fraction. The very strong and extremely strong recycling models are designed to explore the
conditions required for the formation of metal-rich r-II stars.}
\end{deluxetable*}

Finally, we note that the recycled ejecta are expected to mix with pre-existing, low-metallicity halo gas before re-accretion \citep[e.g.,][]{Marinacci_2010}, but we do not explicitly parameterize this dilution in our simplified treatment, which already includes continuous accretion of halo gas. Whether the recycled ejecta and halo gas are mixed before or after accretion makes no difference to the results of our chemical evolution model. Thus, in our models, only the ejecta are explicitly treated as being recycled.

\subsection{Disk model}

The Galactic disk consists of two populations:~the thick and thin disks. In this study, we mainly focus on modeling the thick disk because thick disk stars span a substantially wider metallicity range than thin disk stars, allowing us to trace the overall chemical evolution of the Galaxy (but see Appendix B). We adopt $(\tau_{\rm SF},\tau_{\rm in})=(1,0.5)$ Gyr and a star-formation duration of 2.5 Gyr, motivated by the rapid early formation of the thick disk inferred from stellar ages \citep{Xiang_2022}. These timescales are chosen to be consistent with standard chemical evolution models that reproduce various observational constraints, including the [Mg/Fe] evolution, which is largely insensitive to Galactic recycling (see Figure 7 of Appendix C). With these timescales fixed, the recycling parameters are constrained by the requirement to reproduce both the observed [Eu/Fe] plateau at -2$\lesssim$[Fe/H]$\lesssim$-1 and the declining trend at higher metallicities.

We adopt an initial abundance of [Fe/H]=-3.2, corresponding approximately to the onset of the observed metallicity distribution, below which stars are extremely rare. The initial [Eu/Fe] is set to -0.3, while 0 is also considered as an alternative initial condition. The adopted value of [Eu/Fe]=-0.3 corresponds to [Eu/H]=-3.5, which is approximately equivalent to the lowest Eu abundance inferred for UFDs \citep[{[Ba/H]}$\approx$-4.2, assuming a pure r-process ratio of {[Eu/Ba]}$\approx$0.7;][]{Tsujimoto_2014}, and thus provides a plausible reference for very early chemical abundances.

\subsection{Bulge model}

Given the remarkable similarity in chemical abundance patterns between the Galactic bulge and thick disk \citep{Griffith_2021}, we assume a similar chemical enrichment history for the bulge, but adopt a more intense burst of star formation than in the thick disk \citep[e.g.,][]{Zoccali_2017}, with $(\tau_{\rm SF}, \tau_{\rm in}) = (0.25,0.3)$ Gyr lasting for 1.5 Gyr, together with a long $t_{\rm rec}$ and a large $f_{\rm out}$. For convenience, we summarize in Table 1 the key parameters adopted for all the chemical evolution models presented in this paper, including the thin disk model described in Appendix B and the extreme-recycling models discussed in Section 5.

\section{r-Process enrichment in the Galactic disk} \label{sec:disk}

We show the evolution of [Eu/Fe] within the framework of Galactic recycling, which has been shown to reproduce the observed evolution of [Mg/Fe] (see Appendix C). Figure 2 presents three representative cases. The red and blue curves, which account for the delayed enrichment of SNe products caused by Galactic outflows, reproduce the observed [Eu/Fe] trend well. These resultant [Eu/Fe] evolutions exhibit four distinct features from the outset: (i) a decrease in [Eu/Fe] due to Fe from the CCSN ejecta that remain in the disk until the onset of NSM enrichment\footnote{Increasing the minimum NSM delay time from the adopted value of 10 Myr to 30 Myr \citep{Safarzadeh_2017, Kobayashi_2023} shifts the metallicity at which [Eu/Fe] begins to increase from [Fe/H] $\approx -3.0$ to $\approx -2.8$ in the model with $f_{\rm out}=0.8$, while leaving the subsequent [Eu/Fe] evolution nearly unchanged.}, (ii) an increase due to gradual Eu enrichment by NSMs, (iii) a slight decrease or plateau resulting from a balance between Eu supplied by NSMs and Fe from recycled CCSN ejecta, and (iv) a decrease due to Fe from recycled SN Ia ejecta. 

In this reproduction, delayed contributions from both CCSNe and SNe Ia via Galactic recycling are essential. Delayed enrichment from CCSNe raises the [Eu/Fe] level at low metallicities, with the models showing progressively higher [Eu/Fe] for increasing $f_{\rm out}$, bringing the model results into better agreement with the overall observed trend. The resulting [Eu/Fe] level depends on both $t_{\rm rec}$ and $f_{\rm out}$, with a shorter $t_{\rm rec}$ being particularly important for preventing the [Eu/Fe] level from becoming excessively high (see the bulge case discussed below). In addition, variations in $f_{\rm out}$ across different star-forming environments may contribute to the scatter in the observed [Eu/Fe] distribution. On the other hand, the additional recycling delay of SN Ia ejecta is crucial for producing the decreasing trend in [Eu/Fe] at [Fe/H]$\gtrsim$-1, following a plateau-like feature. Importantly, reproducing the onset of this decline at the corresponding [Fe/H] requires a longer $t_{\rm rec}$ for SNe Ia than for CCSNe.

\vspace{0.4cm}
\begin{figure}[t!]
\includegraphics[width=\columnwidth]{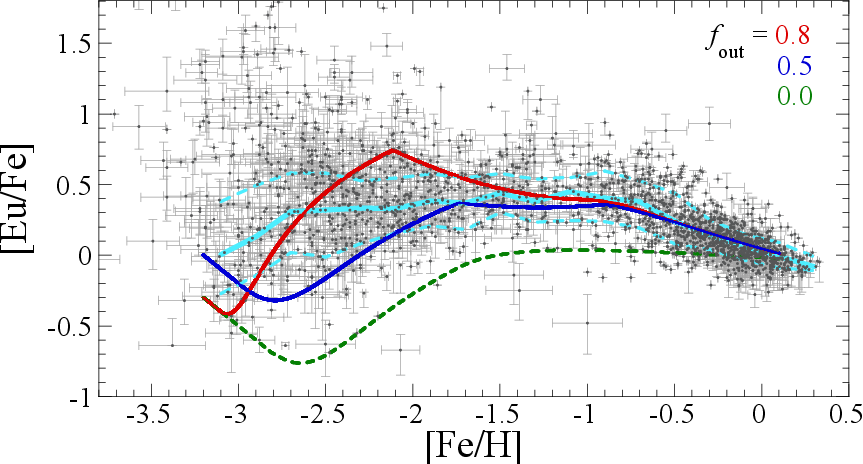}
\caption{Calculated [Eu/Fe] evolution with and without Galactic outflows, compared with observational data from the SAGA database. The green dashed line corresponds to the red line in Fig.~1. The cyan solid line shows the median of the observed [Eu/Fe] values in 0.2 dex bins of [Fe/H], while the cyan dashed lines indicate the corresponding 16th-84th percentile ranges. These statistics are calculated from the SAGA data after excluding stars with [Eu/Fe]$>$0.7 and [Fe/H]$<$-3.2.}
\label{}
\end{figure}

Finally, we discuss the limitations of our simplified modeling and their possible implications in the following four aspects. (i)  Complete re-accretion: A fraction of the gas ejected from the disk by SN-driven outflows may remain in the halo as warm or hot gas without returning to the disk. However, Galactic chemical evolution models that assume the complete re-accretion of SN products have generally been successful in reproducing the observed chemical properties of the Galactic disk. This suggests that complete re-accretion may be a reasonable approximation for the purpose of our present study, although the fraction of permanently expelled material remains uncertain. (ii) Return to the same Galactocentric radius: As discussed above, recycled gas may be displaced from its original radius. However, since the SN frequencies at locations separated by a few kpc within the disk are expected to be similar, the amount of recycled gas leaving and entering a given region should also be comparable. (iii) Homogeneous enrichment: This assumption is inherent to our one-zone model. Relaxing it would introduce spatial variations in [Fe/H] and [X/Fe], potentially contributing to the intrinsic abundance scatter observed in stars. (iv) Full retention of NSM ejecta: If some fraction of NSM ejecta is lost, its effect on the Eu enrichment in our model would be equivalent to a reduction in the effective Eu yield or NSM rate, both of which are subject to substantial uncertainties. Although complete retention is not guaranteed, efficient retention appears to be a plausible possibility. For example, the high [Eu/H] abundances observed in member stars of the UFD Reticulum II suggest that a substantial fraction of the Eu produced by an NSM can be retained even in a very low-mass galaxy \citep{Ji_2016}.

Overall, relaxing these simplified assumptions may alter the detailed abundance tracks. Nevertheless, we expect that their main features and our principal conclusions would remain unchanged with modest adjustments to the model parameters, such as $t_{\rm rec}$ and $f_{\rm out}$.

\section{r-Process enrichment in the Galactic bulge} \label{sec:bulge}

We then explore the evolution of [Eu/Fe] in the Galactic bulge under stronger Galactic recycling. The resulting evolution is shown in Figure 3 and labelled "strong recycling". A notable contrast with the disk case is the presence of an early increasing trend followed by a decreasing trend without a plateau, with the transition occurring around [Fe/H]$\approx-1.5$. This feature is caused by the long $t_{\rm rec}$ of 0.7 Gyr under a sufficiently large $f_{\rm out}$, which delays the re-accretion of CCSN ejecta and allows [Eu/Fe] to reach $\approx +1.5$. The recycling parameters are chosen to reproduce the high [Eu/Fe] values observed in a few metal-poor bulge stars.  We emphasize that the predicted trend represents the mean chemical evolution of the bulge in our one-zone model. Relaxing the assumption of homogeneous enrichment would introduce abundance scatter around this mean trend. Nevertheless, owing to a dearth of data at [Fe/H]$\lesssim$-1, the overall predicted trend, characterized by an initial increase followed by a subsequent decline, remains to be fully tested. Future observations extending to lower metallicities, particularly filling the currently data-poor regime of -1.5$\lesssim$[Fe/H]$\lesssim$-1, will provide a critical test of this prediction.

\begin{figure}[t!]
\includegraphics[width=\columnwidth]{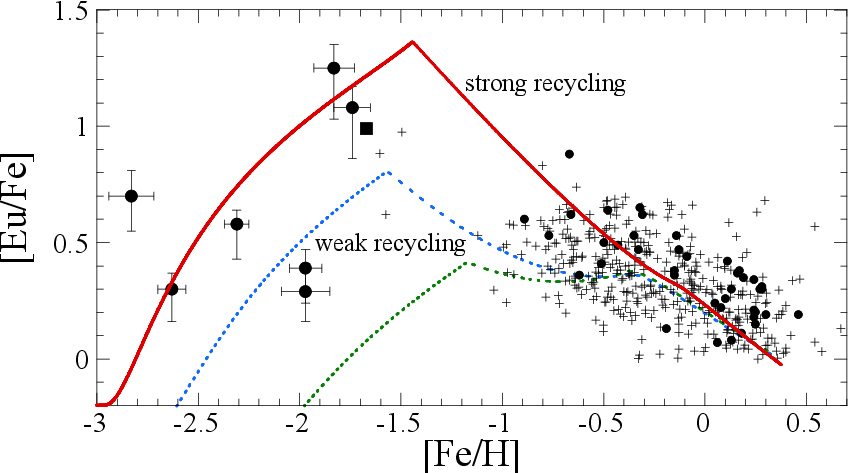}
\caption{Predicted [Eu/Fe] evolution in the Galactic bulge (red line), together with observations. For reference, models with recycling parameters equivalent to those adopted for the disk case are shown by dashed lines (blue:~$f_{\rm out}$=0.8; green:~$f_{\rm out}$=0.5) and labelled as "weak recycling". The initial [Fe/H] is set to -3.2 for all three models, with [Eu/Fe]=-0.3 for the red and blue curves and [Eu/Fe]=0 for the green curve. The observed data are taken from \citet{Johnson_2013} (squares), \citet{Howes_2016} (filled circles with error bars), \citet{Forsberg_2019} (filled circles), and \citet{Duong_2019} (pluses).}
\label{}
\end{figure}

According to this view, highly r-process-enriched stars, classified as r-II stars \citep[{[Eu/Fe]}$>$+0.7 and {[Ba/Eu]}$<$0;][]{Holmbeck_2020}, naturally arise at intermediate metallicities of -2$\lesssim$[Fe/H]$\lesssim$-1 under strong Galactic recycling, which may have been realized in the bulge. This may not directly explain the origin of r-II stars in the Galactic halo, the majority of which have $\mathrm{[Fe/H]}\lesssim$-2.5; however, it suggests that r-II stars may form in a wider range of Galactic environments than previously considered.

\section{Conclusions and Discussion} \label{sec:conc}

\begin{figure}[h!]
\includegraphics[width=\columnwidth]{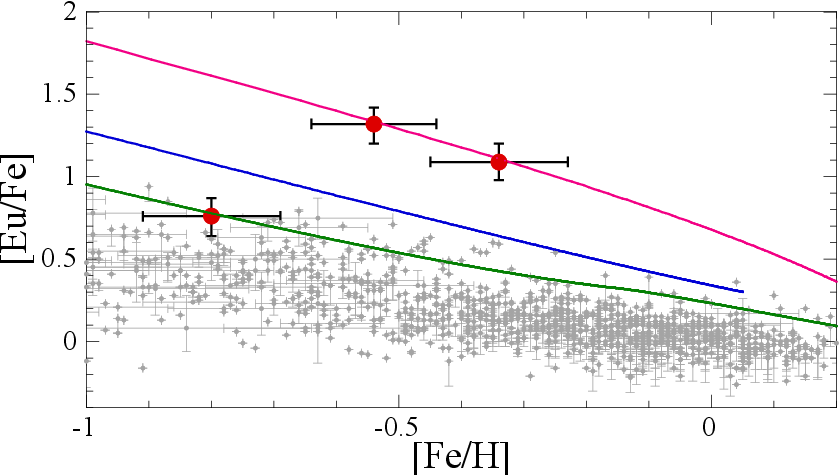}
\caption{Predicted [Eu/Fe] evolution at [Fe/H] $\geq$-1 under strong Galactic recycling, compared with the r-II stars in the thin disk identified by \citet{Xie_2024, Xie_2025} (red filled circles). The green line represents the bulge model shown in Fig.~3. The other two lines show modifications of the bulge model assuming very strong (blue line) and extremely strong (red line) recycling. For the blue line, we adopt $t_{\rm rec}$=1.3 and 1.5 Gyr for CCSNe and SNe Ia, respectively. For the red line, we adopt $t_{\rm rec}$=1.9 Gyr for both CCSNe and SNe Ia, with $f_{\rm out}$=1.0 and star formation lasting for 2 Gyr. These long recycling times represent extreme conditions explored to account for the high [Eu/Fe] abundances of thin-disk r-II stars.}
\label{}
\end{figure}

We show that Galactic recycling induced by both CCSNe and SNe Ia, which preferentially delays enrichment by SNe relative to that by NSMs, plays a key role in shaping the evolution of [Eu/Fe] in the Galaxy. This framework allows Galactic r-process chemical evolution to be explained by NSMs alone, without requiring contributions from MR-SNe or collapsars, whose roles as r-process sites remain debated. Moreover, it predicts that varying the magnitude of Galactic recycling alters the overall behavior of [Eu/Fe] evolution, with stronger recycling allowing for the emergence of r-II stars at intermediate metallicities.

The following three arguments related to our findings are worth highlighting. First, the most mysterious problem in r-process enrichment lies in the very early generations of halo stars; observations suggest that r-process enrichment was already widespread at that time \citep[e.g.,][]{Roederer_2013}, despite the delay times and rarity of these events. Although our model does not address the origin of Eu in the earliest Galactic halo stars, this tension may be alleviated by delayed Fe incorporation through CCSN-driven outflows. Such a scenario could be compatible with the slow enrichment by NSMs within individual units of the proto-Galactic halo.

Second, the presence of r-II stars at intermediate metallicities is a natural prediction of Galactic recycling, as discussed above. The Fornax dwarf spheroidal galaxy contains several r-II stars in the range of -1.5$<$[Fe/H]$<$-1 \citep{Reichert_2021}. Since Fornax may have experienced a galaxy merger in the past \citep[e.g.,][]{delPino_2015}, the resulting starburst and strong outflows could have enhanced recycling and thereby facilitated the formation of these r-II stars.

Finally, our framework has the potential to extend r-II formation to substantially higher metallicities, providing a possible explanation for the recently discovered r-II stars in the thin disk, including those at [Fe/H] $\approx$ -0.4$\pm$0.1 \citep{Xie_2024, Xie_2025}. In this scenario, such metal-rich r-II stars could form with normal [Mg/Fe] ratios under sufficiently strong Galactic recycling in a region of the innermost disk rather than at their current locations. The regions near the ends of the Galactic bar may be promising sites, as they may have experienced enhanced star formation \citep[e.g.,][]{Renaud_2015, Baba_2022}. If such a starburst triggered extremely strong recycling, [Eu/Fe] evolutionary paths such as those shown in Figure 4 could be realized. This would allow r-II stars to form even at [Fe/H]$>$-1, some of which could have migrated to the solar neighborhood by the present day through interactions with the Galactic bar and spiral arms. 

In the extreme model with $t_{\rm rec}$=1.9 Gyr, stars formed after the recycled gas begins to return account for only about 0.5\% of the total stellar population, indicating that the population formed during this final evolutionary phase is intrinsically small. Such extreme evolutionary conditions are likely rare, and the additional requirement of radial migration to the solar neighborhood would further reduce the expected frequency of these r-II stars.

\begin{acknowledgments}
We are deeply grateful to the anonymous referee for the thorough and thoughtful review and constructive comments that have substantially improved the quality of this paper. The authors acknowledge the support from JSPS KAKENHI Grant Nos. 23H00132, 26K22391, and 26H01432 (TT), and 24K07095 and 25K24687 (JB). 
\end{acknowledgments}

\vspace{1cm}
\appendix

\section{Model results for different recycling parameters}

We examine how the model results depend on the recycling parameters in the two cases (Fig.~5). First, we consider stronger recycling induced by CCSNe by varying $f_{\rm out}$ or $t_{\rm rec}$ (left panel). We find that these evolutionary paths remain largely within the data distribution; however, parts of the tracks at [Fe/H]$\lesssim$-1 lie outside the main body of the data. Second, we consider a shorter recycling time for SNe Ia, $t_{\rm rec}=0.2$ Gyr, equivalent to that adopted for CCSNe (right panel). These paths deviate from the decreasing [Eu/Fe] trend traced by the main body of the data at [Fe/H] $\gtrsim$ -1.

It is worth noting that each of the four model results shows a relatively small deviation from the main body of the current data, with all models remaining within the observed scatter. This suggests that Galactic recycling may determine the major features of r-process enrichment, while its variation among different star-forming regions may account for the scatter seen in the observations.

\begin{figure}[h!]
\begin{center}
\includegraphics[width=0.85\columnwidth]{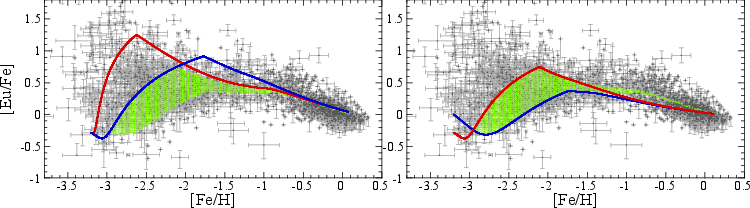}
\end{center}
\caption{\textit{Left}:~Stronger recycling induced by CCSNe, with $f_{\rm out}=0.95$ (red line) and $t_{\rm rec}=0.5$ Gyr (blue line). \textit{Right}:~A shorter recycling time for SNe Ia, $t_{\rm rec}=0.2$ Gyr, with $f_{\rm out}=0.8$ (red line) and 0.5 (blue line) for CCSNe. In both panels, the range of [Eu/Fe]--[Fe/H] distributions spanned by the two fiducial models is shown by the green shaded region.}
\label{}
\end{figure}

\section{r-process enrichment in the thin disk} \label{sec:thindisk}

We assume moderate star formation lasting for 8 Gyr, corresponding to the period from the onset of thin disk formation to the present day, as motivated by the observed age distribution of thin disk stars \citep[e.g.,][]{Haywood_2013, Wu_2023}. The star formation is characterized by ($\tau_{\rm SF}$, $\tau_{\rm in}$) = (2.5, 5) Gyr. The precise choice of the 8 Gyr duration has a negligible effect on our results. As the initial abundances, we adopt a high metallicity of [Fe/H]=0.15 with [Eu/Fe]=0, representing the remaining gas from the thick disk. This choice is motivated by the plausible abundances of the most metal-rich thick disk stars, for which [Eu/H]=[Fe/H] $\approx$ 0.15 (see Fig.~2). Here, we regard the thick disk as the first disk, which was heated up by an ancient merger such as Gaia-Enceladus \citep{Helmi_2018};~this was subsequently followed by the gradual formation of a secondary disk, i.e., the thin disk \citep{Tsujimoto_2019, Spitoni_2019}.

The model results are shown in Figure 6. At very early times, [Fe/H] decreases with time owing to dilution by metal-poor infalling gas. This reverse evolution is short-lived, leaving few stars on these tracks;~the corresponding paths are denoted by dashed lines. Once chemical enrichment by star formation exceeds the effect of gas dilution, the usual evolutionary paths are followed, as shown by the solid lines. We adopt the same Galactic recycling parameters as in the thick disk model, changing only the parameters governing the star formation history. We find that the Galactic recycling model can reproduce a decreasing [Eu/Fe] trend in good agreement with the observations, whereas the conventional model predicts a nearly constant [Eu/Fe] evolution.

\begin{figure}[h!]
\begin{center}
\includegraphics[width=0.45\columnwidth]{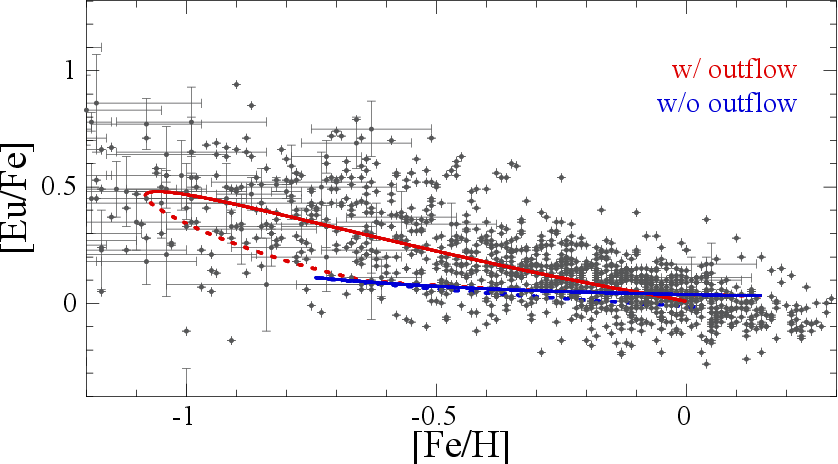}
\end{center}
\caption{Calculated evolution of [Eu/Fe] in the thin disk for models with and without Galactic outflows, using the adopted parameters. For the recycling model, we adopt $t_{\rm rec}$=0.2 Gyr and $f_{\rm out}$=0.8 for CCSNe, and $t_{\rm rec}$=0.7 Gyr and $f_{\rm out}$= 1 for SNe Ia.}
\label{}
\end{figure}

\section{[Mg/Fe] and [Eu/Mg] evolutions}

A basic requirement for any chemical evolution model is that it reproduce the observed evolution of [$\alpha$/Fe], as exemplified by [Mg/Fe], for which a large amount of observational data is available. Here, we show in Figure 7 that our Galactic recycling models satisfy this requirement. This result is consistent with the finding of \citet{Spitoni_2009} that Galactic fountains have little effect on the chemical evolution of SN-produced elements in their models. In contrast, the substantial effect of Galactic recycling on [Eu/Fe] in our model arises from the different enrichment histories of NSM and SN ejecta, with the latter undergoing delayed recycling.

\begin{figure}[h!]
\begin{center}
\includegraphics[width=0.85\columnwidth]{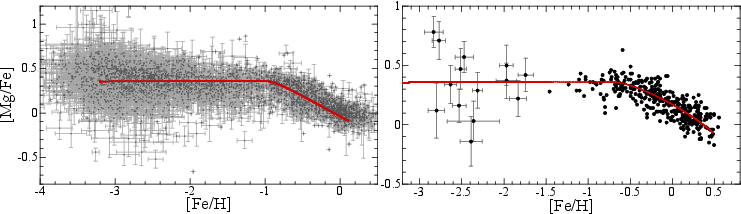}
\end{center}
\caption{Calculated evolution of [Mg/Fe] in the Galactic recycling models, compared with the observations. \textit{Left}: The Galactic disk case, with $t_{\rm rec}$=0.2 Gyr and $f_{\rm out}$=0.8. The observational data are from the SAGA database. \textit{Right}: The Galactic bulge case, with the parameters for the strong recycling model in Figure 3. The observational data are compiled by \cite{Tsujimoto_2019}, together with those of \citet{Howes_2016} (filled circles with error bars).}
\label{}
\end{figure}

We also compare the predicted [Eu/Mg] evolution with observations of Galactic disk and bulge stars in Figure 8. Since Mg is predominantly produced by CCSNe, [Eu/Mg] provides a useful diagnostic of the relative enrichment by NSMs and CCSNe, with reduced sensitivity to the Fe contribution from SNe Ia. The model broadly reproduces the observed [Eu/Mg] trends in both environments, including the enhanced [Eu/Mg] ratios at intermediate metallicities and their subsequent decline toward higher metallicities. In particular, the stronger recycling adopted for the bulge produces a more pronounced enhancement in [Eu/Mg]. Although the limited number of metal-poor bulge stars prevents a firm determination of the predicted peak, the available observations are consistent with this behavior. Because the model parameters are already constrained by the [Eu/Fe] and [Mg/Fe] trends, the agreement in [Eu/Mg] should be regarded as an additional consistency check rather than an entirely independent validation.

\begin{figure}[h!]
\begin{center}
\includegraphics[width=0.85\columnwidth]{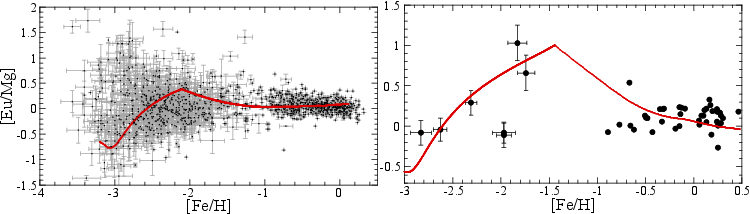}
\end{center}
\caption{Calculated evolution of [Eu/Mg] in the Galactic recycling models, compared with the observations. \textit{Left}: The Galactic disk case. \textit{Right}: The Galactic bulge case. The observational data are from \citet{Forsberg_2019}, combined with Mg abundances from \citet{Jonsson_2017}, together with those of \citet{Howes_2016} (filled circles with error bars).}
\label{}
\end{figure}


\bibliography{sample701}{}
\bibliographystyle{aasjournalv7}



\end{document}